\documentclass[11pt,a4paper]{article}
\usepackage[T1]{fontenc}
\usepackage{lmodern,microtype}
\usepackage[margin=25mm]{geometry}
\usepackage{amsmath,amssymb,amsthm,booktabs,tabularx,array}
\usepackage[square,numbers,sort]{natbib}
\usepackage{xcolor}
\usepackage{tikz}
\usepackage{enumitem}
\usepackage[pagebackref,colorlinks=true,linkcolor=blue!45!black,
  citecolor=green!40!black,urlcolor=blue!40!black]{hyperref}
\usepackage{needspace}
\usepackage[capitalise,noabbrev]{cleveref}
\hypersetup{pdftitle={On Problems Exactly as Hard as FPT = W[1]},
  pdfauthor={Tomohiro Koana and Soh Kumabe}}

\newcommand*{\doi}[1]{%
  \begingroup
    \urlstyle{rm}%
    doi:~\href{https://doi.org/#1}{\nolinkurl{#1}}%
  \endgroup
}
\renewcommand*{\backref}[1]{}
\renewcommand*{\backrefalt}[4]{%
  \ifcase #1%
  \or [p.~#2.]%
  \else [pp.~#2.]%
  \fi
}

\AtBeginDocument{%
  \DeclareFontShape{T1}{lmr}{m}{scit}{<-> ec-lmcsc10}{}%
  \DeclareFontShape{T1}{lmr}{bx}{sc}{<-> ec-lmcsc10}{}%
}

\theoremstyle{plain}
\newtheorem{theorem}{Theorem}[section]
\newtheorem*{mldrestatement}{Theorem~\ref{thm:mld}}
\newtheorem{lemma}[theorem]{Lemma}
\newtheorem*{hashrestatement}{Lemma~\ref{lem:hash}}

\newtheorem{proposition}[theorem]{Proposition}
\newtheorem{claim}[theorem]{Claim}
\theoremstyle{remark}

\crefname{claim}{Claim}{Claims}
\newenvironment{claimproof}
  {\begin{proof}}
  {\end{proof}}

\newcommand{\FPT}{\mathsf{FPT}}
\newcommand{\Wone}{\mathsf{W[1]}}

\newcommand{\step}[1]{\par\smallskip\noindent\emph{#1.}\ }
\title{On Problems Exactly as Hard as \texorpdfstring{$\FPT=\Wone$}{FPT = W[1]}}
\author{Tomohiro Koana\thanks{Graduate School of Information Science and
  Technology, The University of Tokyo, Japan.}
  \and Soh Kumabe\thanks{CyberAgent, Inc., Tokyo, Japan.}}
\date{}

\newcommand{\mldstatement}{%
Assume $\FPT=\Wone$. Given a monotone circuit $C$ with $\|C\|$ gates and an integer~$k$,
one can decide in time $2^{o(k)}\|C\|^{O(1)}$ whether the output of $C$
contains a multilinear monomial of degree~$k$.
}

\newcommand{\hashstatement}{%
Let $V$ be a set of size~$n$, and let $k$ and $r$ be integers with
$2\le r\le\log k$. One can deterministically compute in time
$2^{O(k/r)}n^{O(1)}$ a family of maps $V\to[2rk]$ such that every subset of
$V$ of size at most $k$ is mapped injectively by some member of the family.
}

\begin{document}
\maketitle

\begin{abstract}
We identify natural problems whose subexponential-time
solvability is equivalent to $\FPT=\Wone$. They are \textsc{Set Cover}
parameterized by universe size, \textsc{Unweighted Steiner Tree} by the number
of terminals, \textsc{Connected Vertex Cover} by solution size, and
\textsc{Directed $k$-Path} by~$k$. Our main result is
that, assuming $\FPT=\Wone$, a multilinear monomial of degree $k$ in the
polynomial computed by a monotone circuit can be detected in
time $2^{o(k)}$ times a polynomial in the circuit size. The algorithms for
the individual problems then follow from known constructions.
\end{abstract}

\section{Introduction}\label{sec:intro}

Lower bounds in fine-grained and parameterized complexity are conditional on
hypotheses such as the Exponential Time Hypothesis (ETH), the \textsc{3SUM}
hypothesis, and the \textsc{APSP} hypothesis. All three have recently been refuted:
\textsc{3-SAT} on $n$ variables can be solved in time
$2^{o(n)}$~\citep{anthropiceth,openaieth}, \textsc{3SUM} in truly subquadratic time,
and \textsc{APSP} in truly subcubic time~\citep{almanvw}. The lower bounds derived
from these hypotheses have thereby lost their basis, and any other
hypothesis may be the next to fall.

A lower bound is robust against such developments if it is
\emph{equivalent} to its hypothesis, that is, if the problem has a faster
algorithm exactly when the hypothesis fails. As long as the hypothesis
holds, the known algorithms are then essentially optimal, and once it
fails, faster algorithms follow immediately. Cygan et al.~\citep{cygan}
asked for equivalences of this kind with the Strong Exponential Time
Hypothesis, under the name \emph{problems as hard as \textsc{CNF-SAT}}.

We prove such equivalences for subexponential time. Each problem we
consider can be solved in time $2^{O(p)}$ times a polynomial in the input
size, where $p$ is its parameter, and ETH was known to rule out time
$2^{o(p)}$ times a polynomial. We show that, for each of these problems,
the nonexistence of a $2^{o(p)}$-time algorithm is equivalent to the
central hypothesis of parameterized complexity, $\FPT\neq\Wone$.

ETH was known to imply $\FPT\neq\Wone$~\citep{chenetal}, but the converse remains open.
The hypothesis $\FPT\neq\Wone$ may therefore play a role similar to that of
ETH in establishing running-time lower bounds.
A classical example is \textsc{CNF-SAT} with clauses of
unbounded length on $n$ variables and $m$ clauses: a
$2^{o(n)}(n+m)^{O(1)}$-time algorithm would imply
$\FPT=\Wone$~\citep{chengrohe}, and whether the converse holds is open.
Since the refutation of ETH, there has been growing interest in
running-time lower bounds under $\FPT\neq\Wone$~\citep{reverse,molter}.

\subsection{Our result}\label{sec:result}

We write $2^{o(p)}$ for a factor
bounded by $2^{p/\delta(p)}$, where $\delta$ is computable, positive,
and nondecreasing, with $\delta(p)\to\infty$.
We assume that graphs have $n$
vertices and $m$ edges. We consider the following problems.
\begin{itemize}[itemsep=2pt]
\item \textsc{Set Cover}: given a universe $U$ of $n$ elements, subsets
  $S_1,\dots,S_m$ of~$U$, and an integer~$t$, is there $I\subseteq[m]$ with
  $|I|\le t$ and $\bigcup_{i\in I}S_i=U$? The parameter is~$n$.
\item \textsc{Unweighted Steiner Tree}: given an undirected graph~$G$, a set $T$ of $k$
  terminal vertices, and a budget~$t$, is there a tree subgraph of $G$ that contains
  $T$ and has at most $t$ edges? The parameter is~$k$.
\item \textsc{Connected Vertex Cover}: given an undirected graph $G$ and an integer~$k$, is there a
  set $C$ of at most $k$ vertices that meets every edge and induces a
  connected subgraph? The parameter is~$k$.
\item \textsc{Directed $k$-Path}: given a directed graph $G$ and~$k$,
  does $G$ have a directed path on exactly $k$ vertices? The parameter is~$k$.
\end{itemize}

\Needspace{4\baselineskip}
\begin{theorem}[Main theorem]\label{thm:main}
The following statements are equivalent.
\begin{enumerate}[label=\textup{(\arabic*)},ref=\arabic*,itemsep=2pt]
\item\label{it:w1} $\FPT=\Wone$.
\item\label{it:sc} \textsc{Set Cover} is solvable in time $2^{o(n)}(n+m)^{O(1)}$.
\item\label{it:st} \textsc{Unweighted Steiner Tree} is solvable in time
  $2^{o(k)}(n+m)^{O(1)}$.
\item\label{it:cvc} \textsc{Connected Vertex Cover} is solvable in time
  $2^{o(k)}(n+m)^{O(1)}$.
\item\label{it:dp} \textsc{Directed $k$-Path} is solvable in time
  $2^{o(k)}(n+m)^{O(1)}$.
\end{enumerate}
\end{theorem}

Thus, if $\FPT\neq\Wone$, then none of these problems can be solved in
subexponential time, and every hypothesis that implies one of these lower
bounds already implies $\FPT\neq\Wone$. If $\FPT=\Wone$, then all of them
can be solved in subexponential time. In particular, a subexponential
algorithm for one of the problems gives subexponential algorithms for all
of them.

In contrast to \textsc{Directed $k$-Path}, \textsc{Undirected $k$-Path}
admits an unconditional deterministic $2^{o(k)}(n+m)^{O(1)}$-time
algorithm, which we obtained by prompting ChatGPT.\footnote{Saket Saurabh
obtained it independently~\citep{saurabhpath}.}

Our main contribution is the algorithmic direction. Indeed, all our
algorithms follow from the following general theorem about \emph{monotone
circuits}, which have inputs $0$, $1$, and variables, and binary addition
and multiplication gates. A monomial is \emph{multilinear} if no variable
occurs in it more than once.

\begin{theorem}\label{thm:mld}
\mldstatement
\end{theorem}

To prove it, we first use color coding to hash the variables to $2rk$
labels, for a parameter $r$ that grows slowly with~$k$. Each monomial of
the output comes from a \emph{parse tree}~\citep{malodportier}, which
corresponds to one way of multiplying out the circuit. We split a parse tree of a multilinear
monomial of degree $k$ into $O(r)$ connected parts with about $k/r$
variables each, and assemble the parts with an FPT algorithm for
\textsc{Multicolored Clique} on instances with $O(r)$ parts and
$2^{O((k/r)\log r)}\|C\|^{O(1)}$ vertices. Assuming $\FPT=\Wone$, this
runs in time $2^{o(k)}\|C\|^{O(1)}$. The algorithms for the individual
problems then follow from known constructions (\cref{sec:alg}).

For the converse (\cref{sec:hard}), we reduce \textsc{Clique} to each
problem with a parameter that is logarithmic in the input size for fixed
clique size. The reductions to \textsc{Set Cover}, \textsc{Unweighted
Steiner Tree}, and \textsc{Connected Vertex Cover} are
known~\citep{cygan,reverse}. For \textsc{Directed $k$-Path}, we give a
direct reduction.\footnote{Saket Saurabh independently obtained this
implication~\citep{saurabhpath}.}

\subsection{Related work}

\paragraph{Multilinear monomial detection.}
Here $O^*(\cdot)$ suppresses factors polynomial in the input length.
Koutis used multilinear monomial detection for paths and
packings~\citep{koutis}, and Williams refined the method to solve
\textsc{$k$-Path} in randomized time $O^*(2^k)$~\citep{williams}. Koutis and
Williams extended the group-algebra method to give randomized $O^*(2^k)$ time
for detecting a degree-$k$ multilinear monomial in a monotone
circuit~\citep{koutiswilliams}. Applied to the degree-$k$ component, the
polynomial sieves behind determinant sums~\citep{determinantsums} and narrow
sieves~\citep{narrowsieves} give randomized $O^*(2^k)$ time for general
arithmetic circuits over fields of characteristic
two~\citep{determinantalsieving}. Determinantal sieving gives
the same running time when the monomial's support must be a basis of a
rank-$k$ linear matroid represented over the same
field~\citep{determinantalsieving}.

For skewed circuits, in which one input of each multiplication gate has
only polynomially many monomials, Nederlof obtains deterministic time
$O^*(2^{k+O(\sqrt{k}\log^2 k)})$ using dynamic representative
sets~\citep{nederlofdynamic}.
\Cref{thm:mld} gives a
combinatorial algorithm for monotone circuits that achieves deterministic
subexponential time under $\FPT=\Wone$.

\paragraph{Known algorithms.}
\textsc{Set Cover} on a universe of size $n$ can be solved in time $O^*(2^n)$ by
dynamic programming over subsets~\citep{fominkratsch} or by
inclusion--exclusion~\citep{coveringpacking}.
For every fixed bound on the size of the input sets, Chen et
al.~\citep{chenmaozhang} and Koana et
al.~\citep{koanakumabenederlof} give deterministic
$O^*(2^{o(n)})$-time algorithms. These results refute the \textsc{Set Cover}
Conjecture of Cygan et al.~\citep{cygan}.

For \textsc{Weighted Steiner Tree} with $k$ terminals, the Dreyfus--Wagner algorithm
takes time $O^*(3^k)$~\citep{dreyfuswagner}, and Fuchs et al.\ give an
$O^*((2+\epsilon)^k)$-time algorithm for every fixed
$\epsilon>0$~\citep{fuchssteiner}. For polynomially bounded positive integer
weights, including unit weights, Bj{\"o}rklund et
al.~\citep{fastsubsetconvolution} obtain time $O^*(2^k)$ using
fast subset convolution. Nederlof~\citep{nederlof} obtains the
same bound using branching walks.

For \textsc{Connected Vertex Cover} with solution size~$k$, M{\"o}lle et al.\ give
an $O^*(2.7606^k)$-time algorithm~\citep{enumerateexpand}. Cut and Count gives
a randomized $O^*(2^k)$-time algorithm~\citep{cutcount}, and
Cygan gives a deterministic algorithm with the same bound and polynomial
space~\citep{cygancvc}.

Color coding gives a deterministic $2^{O(k)}(n+m)^{O(1)}$-time algorithm for
\textsc{Directed $k$-Path}~\citep{alonyusterzwick}, and Williams's algorithm
runs in randomized time $O^*(2^k)$~\citep{williams}. Tsur gives a deterministic
$O^*(2.554^k)$-time algorithm~\citep{tsurpath}, and Nederlof gives
deterministic time $O^*(2^{k+o(k)})$ even with word-sized edge
weights~\citep{nederlofdynamic}. For \textsc{Undirected $k$-Path}, the narrow sieve
gives randomized time $O^*(1.66^k)$~\citep{narrowsieves}.

\paragraph{Organization.}
\Cref{sec:alg} proves that $\FPT=\Wone$ gives each fast algorithm, and
\cref{sec:hard} proves the converse. \Cref{sec:remarks} discusses
miniaturization and an open question, and \cref{sec:hash} proves the hashing
lemma.

\section{\texorpdfstring{$\FPT=\Wone$}{FPT = W[1]} implies fast algorithms}\label{sec:alg}

We encode solutions as multilinear monomials in polynomial-size circuits.
\Cref{sec:circuits} proves \cref{thm:mld}, and \cref{sec:applications}
applies it to each problem.

\subsection{Finding multilinear monomials}\label{sec:circuits}

We first recall the theorem proved in this subsection.

\begin{mldrestatement}
\mldstatement
\end{mldrestatement}

Here a \emph{monotone circuit} over variables~$x_v$, $v\in U$, has input gates
$0$, $1$, and~$x_v$, and addition and multiplication gates with two inputs.
Its size $\|C\|$ is its number of gates. A monomial is \emph{multilinear} if no
variable occurs in it more than once.

We first apply color coding to reduce the number of variables to $2rk$,
for a parameter $r$ that grows slowly with~$k$. We then describe the
monomials of the output by parse trees and split a parse tree of a
multilinear monomial of degree~$k$ into fewer than $6r$ connected parts,
each containing at most $\lceil k/r\rceil$ of its variables. Finally, we
reduce to \textsc{Multicolored Clique}: given a graph whose vertex set is
partitioned into $q$ parts, decide whether it has a \emph{multicolored
clique}, a clique with one vertex in each part. We construct instances that have one part
for each part of the split.

\paragraph*{Color coding.}
To make the running time independent of the number of variables, we hash
the variables to $2rk$ labels. The following lemma is a variant of color
coding \citep{alonyusterzwick} with $2rk$ instead of $k$ colors.

\begin{lemma}\label[lemma]{lem:hash}
\hashstatement
\end{lemma}

Random maps give a simple randomized alternative. For a fixed
$S\subseteq V$ of size $s\le k$, a uniformly random map $V\to[2rk]$ is injective on $S$ with probability
\[
  \prod_{i=0}^{s-1}\Bigl(1-\frac{i}{2rk}\Bigr)
  \ge \exp\Bigl(-2\sum_{i=0}^{s-1}\frac{i}{2rk}\Bigr)
  \ge e^{-k/(2r)},
\]
using $\ln(1-z)\ge-2z$ for $0\le z\le1/2$. The deterministic construction
is more involved and is given in \cref{sec:hash}.

\paragraph{Parse trees.}
We use parse trees~\citep{malodportier}. A \emph{parse tree for a gate $h$}
is a rooted tree whose nodes are
labeled by gates, with the root labeled by~$h$, such that a node
labeled by a multiplication gate has two children, labeled by its two
inputs, a node labeled by an addition gate has one child, labeled by one
of its inputs, and a node labeled by an input gate is a leaf. The
\emph{monomial} of the parse tree is the product of the values $0$, $1$, or
$x_v$ of its leaves.

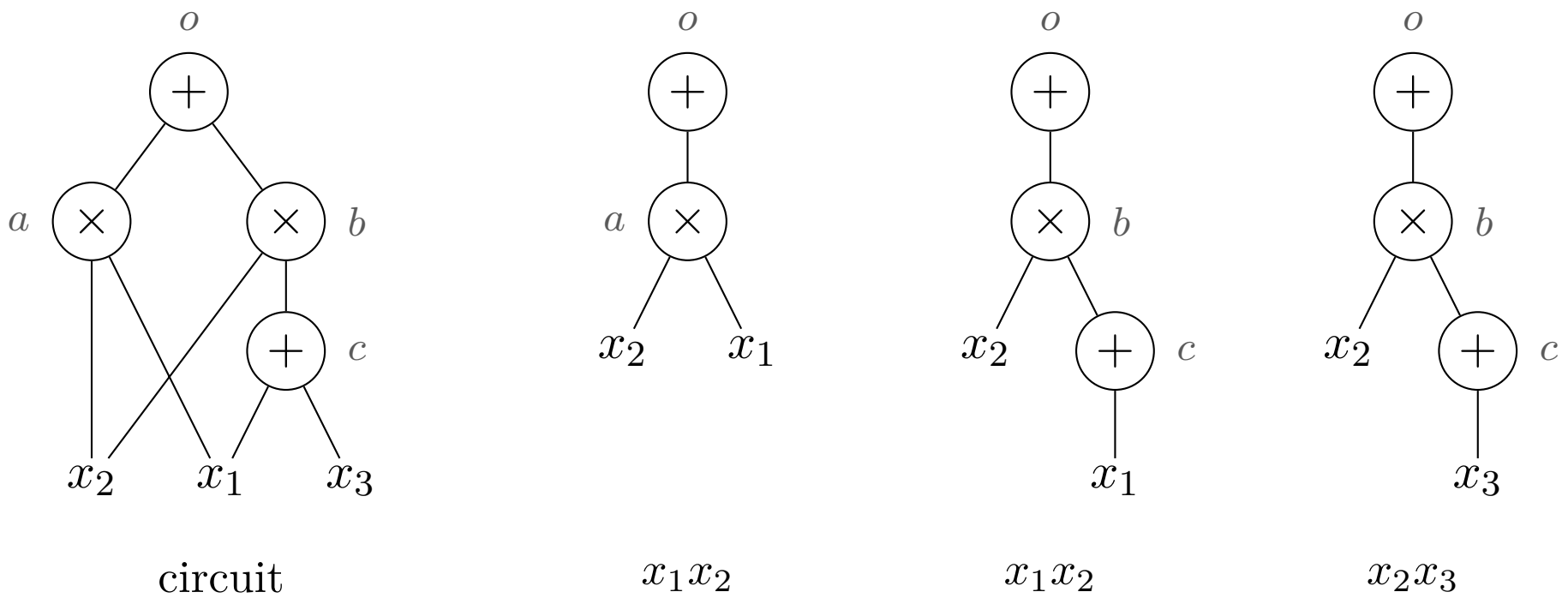
\begin{figure}[t]
\centering
\begin{tikzpicture}[
  gate/.style={circle,draw,minimum size=6mm,inner sep=0pt},
  var/.style={inner sep=1.5pt},
  gatename/.style={font=\footnotesize,text=black!65,label distance=1pt},
  x=1cm,y=1cm]
  \begin{scope}
    \node[gate,label={[gatename]above:$o$}] (o) at (-0.25,3) {$+$};
    \node[gate,label={[gatename]left:$a$}] (a) at (-1,2) {$\times$};
    \node[gate,label={[gatename]right:$b$}] (b) at (0.5,2) {$\times$};
    \node[gate,label={[gatename]right:$c$}] (c) at (0.5,1) {$+$};
    \node[var] (x2) at (-1,0) {$x_2$};
    \node[var] (x1) at (0,0) {$x_1$};
    \node[var] (x3) at (1,0) {$x_3$};
    \draw (o) -- (b) (o) -- (a) (b) -- (c) (b) -- (x2)
          (a) -- (x1) (a) -- (x2) (c) -- (x3) (c) -- (x1);
    \node[font=\small] at (0,-0.75) {circuit};
  \end{scope}
  \begin{scope}[xshift=3.6cm]
    \node[gate,label={[gatename]above:$o$}] (o) at (0,3) {$+$};
    \node[gate,label={[gatename]left:$a$}] (a) at (0,2) {$\times$};
    \node[var] (x2) at (-0.5,1) {$x_2$};
    \node[var] (x1) at (0.5,1) {$x_1$};
    \draw (o) -- (a) (a) -- (x1) (a) -- (x2);
    \node[font=\small] at (0,-0.75) {$x_1x_2$};
  \end{scope}
  \foreach \offset/\leaf in {6.4/1,9.2/3}{
  \begin{scope}[xshift=\offset cm]
    \node[gate,label={[gatename]above:$o$}] (o) at (0,3) {$+$};
    \node[gate,label={[gatename]right:$b$}] (b) at (0,2) {$\times$};
    \node[gate,label={[gatename]right:$c$}] (c) at (0.5,1) {$+$};
    \node[var] (x2) at (-0.5,1) {$x_2$};
    \node[var] (leaf) at (0.5,0) {$x_{\leaf}$};
    \draw (o) -- (b) (b) -- (c) (b) -- (x2) (c) -- (leaf);
    \node[font=\small] at (0,-0.75) {$\ifnum\leaf=1 x_1x_2\else x_2x_3\fi$};
  \end{scope}
  }
\end{tikzpicture}
\caption{The circuit on the left computes $2x_1x_2+x_2x_3$ at its output
gate~$o$. The three parse trees for $o$ appear to the right, with their
monomials below.}
\label{fig:parse}
\end{figure}

Multiplying out the polynomial computed at $h$ gives the monomials of the
parse trees for~$h$. As no coefficient is negative, nothing cancels, so a
monomial occurs in this polynomial exactly when it is the monomial of some
parse tree for~$h$.
For example, the output gate $o$ of the circuit in \cref{fig:parse}
computes $x_1x_2+(x_1+x_3)x_2=2x_1x_2+x_2x_3$. Two of the three parse
trees for $o$ have monomial $x_1x_2$, giving its coefficient $2$.
The third has monomial $x_2x_3$.

\paragraph*{Splitting parse trees.}
For a node $t$ of a rooted tree, the \emph{subtree at $t$} consists of $t$
and its descendants.
To find a multilinear monomial, we split a parse tree into a few
connected sets of nodes with few variables each.
\citet{belova} give a related decomposition of a tree into
edge-disjoint subtrees.

\Needspace{9\baselineskip}
\begin{lemma}\label[lemma]{lem:split}
Let $\mathcal{P}$ be a rooted tree in which every node has at most two
children, let $M$ be a set of $k$ nodes of~$\mathcal{P}$, and let $r$
be an integer. Then the nodes of $\mathcal{P}$ can be partitioned into fewer
than $6r$ sets with the following properties.
\begin{itemize}[itemsep=1pt]
\item Each set induces a connected subgraph of~$\mathcal{P}$.
\item Each set contains at most $\lceil k/r\rceil$ elements of~$M$.
\item Contracting each set to a single node gives a rooted tree in which
  every node has at most two children.
\end{itemize}
\end{lemma}

\begin{proof}
Process the nodes of $\mathcal{P}$ in postorder. At each node~$v$, select $v$ if its
subtree contains more than $k/r$ elements of $M$ outside the subtrees at
previously selected nodes. Fewer than $r$ nodes are selected. Let $Z$ be
their closure under lowest common ancestors, so $|Z|<2r$. Every component
of $\mathcal{P}-Z$ has at most $k/r$ elements of~$M$.

Output the partition consisting of the singletons $\{z\}$ for $z\in Z$
and the components of $\mathcal{P}-Z$. Each component has at most one child in~$Z$,
since the lowest common ancestor of two such children would belong to~$Z$.
There are at most $1+2|Z|$ components, since the root of each component
is either the root of $\mathcal{P}$ or a child of a node in~$Z$. The partition
therefore has at most $1+3|Z|$ parts and hence fewer than $6r$. Each
part has at most two children in the contracted tree.
\end{proof}

Now we are ready to prove \cref{thm:mld}.

\begin{proof}[Proof of \cref{thm:mld}]
Let $r$ be a positive integer with $r\le\log k$, which we choose at the end
of the proof, and let $\Delta=\lceil k/r\rceil$.

\step{Color coding}
Compute the family of \cref{lem:hash} for the set $U$ of variables. For
each map $\psi$ in it, let $C_\psi$ be obtained from $C$ by relabeling each
input gate $x_v$ with the variable~$y_{\psi(v)}$. Since no coefficients are
negative, the output of $C_\psi$ contains a multilinear monomial of
degree~$k$ exactly when the output of $C$ contains one on whose variables
$\psi$ is injective. It therefore suffices to solve the problem for each~$C_\psi$,
and from now on we assume that $C$ has $n=2rk$ variables~$x_v$,
$v\in U$.

\step{The algorithm}
Consider a parse tree $\mathcal P$ for the output gate whose monomial is
multilinear of degree~$k$. By \cref{lem:split}, the nodes of $\mathcal P$
can be partitioned into fewer than $6r$ connected parts, each containing
at most $\Delta$ variable leaves of~$\mathcal P$, such that
contracting each part to a single node gives a rooted tree $\mathcal T$
with at most two children per node. We guess
\begin{itemize}[itemsep=1pt]
\item the rooted tree~$\mathcal T$, with its nodes numbered from $1$ to
  $|V(\mathcal T)|$ and its root assigned number $1$, and
\item for each node~$i$, the number $d_i$ of variable leaves of $\mathcal P$
  in the part represented by~$i$, with $0\le d_i\le\Delta$ and $\sum_i d_i=k$.
\end{itemize}
For each guess, we build an instance of \textsc{Multicolored Clique} with
one part for each node of~$\mathcal T$. We accept if the instance for some
guess has a multicolored clique.

Let $\mathrm{ch}(i)$ be the set of children of $i$ in~$\mathcal T$.
A vertex in part $i$ describes the part of the parse tree represented by~$i$.
Formally, the vertices of part $i$ are the tuples $(g,(g_j)_{j\in\mathrm{ch}(i)},S)$
of a gate $g$ of~$C$, a gate $g_j$ of $C$ for each child $j$ of $i$ in~$\mathcal T$,
and a set
$S\subseteq U$ of size~$d_i$, for which both of the following conditions hold.
\begin{enumerate}[label=(V\arabic*),ref=V\arabic*,itemsep=1pt]
\item\label{it:cc-root} If $i=1$, then $g$ is the output gate of~$C$.
\item\label{it:cc-local} There is a parse tree for $g$ with the following
  properties. For each child $j$ of~$i$, the tree contains a node $s_j$
  labeled by~$g_j$. The subtrees at the nodes $s_j$ are pairwise disjoint.
  The labels of the leaves of the tree outside these subtrees multiply to
  $\prod_{v\in S}x_v$.
\end{enumerate}
Vertices $(g,(g_j)_j,S)$ in part $i$ and $(g',(g'_j)_j,S')$ in part
$i'\ne i$ are adjacent if
\begin{enumerate}[label=(E\arabic*),ref=E\arabic*,itemsep=1pt]
\item\label{it:cc-disjoint} $S\cap S'=\varnothing$, and
\item\label{it:cc-match} if $i'$ is a child of~$i$, then $g_{i'}=g'$.
\end{enumerate}

\step{Correctness}
The following two claims show that the algorithm is correct.

\begin{claim}\label[claim]{cl:clique-to-monomial}
If the instance for some guess has a multicolored clique, then the output of $C$
contains a multilinear monomial of degree~$k$.
\end{claim}

\begin{claimproof}
Take a multicolored clique, with vertex $(g^i,(g^i_j)_j,S^i)$ in part~$i$. By~(\ref{it:cc-match}),
$g^i_j=g^j$ for every child $j$ of~$i$. For each~$i$, take a parse tree
$Q_i$ for $g^i$ with nodes $s_j$ as in~(\ref{it:cc-local}). For the nodes
$i$ of $\mathcal T$ from the leaves to the root, let $\mathcal P_i$ be
obtained from $Q_i$ by replacing the subtree at each $s_j$ by~$\mathcal P_j$.
Since $s_j$ is labeled by $g^j$ and $\mathcal P_j$ is a
parse tree for~$g^j$, $\mathcal P_i$ is a parse tree for~$g^i$. Its
monomial is the product of $\prod_{v\in S^{i'}}x_v$ over the nodes $i'$ in
the subtree of $\mathcal T$ at~$i$. By~(\ref{it:cc-root}), $\mathcal P_1$
is a parse tree for the output gate with monomial
$\prod_i\prod_{v\in S^i}x_v$. This monomial is multilinear since the sets
$S^i$ are disjoint by~(\ref{it:cc-disjoint}), and has degree $\sum_id_i=k$.
\end{claimproof}

\begin{claim}\label[claim]{cl:monomial-to-clique}
If the output of $C$ contains a multilinear monomial of degree~$k$, then
the instance for some guess has a multicolored clique.
\end{claim}

\begin{claimproof}
Let $\mathcal P$ be a parse tree for the output gate whose monomial is multilinear of
degree~$k$. Its leaves have value $1$ or a variable, and exactly $k$ of them
carry variables, all distinct. Apply \cref{lem:split} to $\mathcal P$ with $M$ the
set of these $k$ leaves. This gives fewer than $6r$ parts $V_1,V_2,\dots$,
each containing at most $\Delta$ variable leaves of~$\mathcal P$. Number the parts so
that $V_1$ contains the root of~$\mathcal P$, and let $t_i$ be the node of $V_i$
closest to the root. Obtain $\mathcal T$ by contracting each part $V_i$
to node~$i$. Then $j$ is a child of $i$ exactly when the parent of
$t_j$ lies in~$V_i$. The subtree of $\mathcal P$ at $t_i$ consists of $V_i$ and the
subtrees at $t_j$ for the children $j$ of $i$ in~$\mathcal T$.

Let $g^i$ be the label of~$t_i$, and let $S^i$ be the set of variables at
the leaves of $\mathcal P$ in~$V_i$. We show that the tuples
$(g^i,(g^j)_{j\in\mathrm{ch}(i)},S^i)$ form a multicolored clique in the instance for
the guess $\mathcal T$ and $d_i=|S^i|$. Condition~(\ref{it:cc-root}) holds
since $t_1$ is the root. For~(\ref{it:cc-local}), take the subtree at $t_i$
and $s_j=t_j$. The leaves outside the subtrees at the nodes $t_j$ are the
leaves of $\mathcal P$ in~$V_i$. Condition~(\ref{it:cc-disjoint}) holds since
the monomial of $\mathcal P$ is multilinear, and~(\ref{it:cc-match}) holds by
construction.
\end{claimproof}

\step{Running time}
There are $2^{O(k/r)}\|C\|^{O(1)}$ circuits~$C_\psi$. For each of them, there
are $2^{O(r\log r)}$ trees $\mathcal T$ with fewer than $6r$ nodes and at
most $(\Delta+1)^{6r}$ choices of the integers~$d_i$, so $2^{O(r\log k)}$
guesses in total. A vertex consists of at most three gates and a set of at
most $\Delta$ of the $n=2rk$ variables. Since
$\sum_{s\le\Delta}\binom ns\le(en/\Delta)^\Delta\le(2er^2)^\Delta$, each
instance has $n'\le2^{O((k/r)\log r)}\|C\|^{O(1)}$ vertices.

To check~(\ref{it:cc-local}) for a tuple $(g,(g_j)_j,S)$ in part~$i$, we
run a bottom-up dynamic program on the circuit~$C$. For each gate~$h$, we
compute the list of all pairs $(S',J)$ such that $S'\subseteq S$,
$J\subseteq\mathrm{ch}(i)$, and~(\ref{it:cc-local}) holds with~$h$,~$S'$,
and $J$ in place of~$g$,~$S$, and $\mathrm{ch}(i)$, respectively.

For an input gate $1$, we include $(\varnothing,\varnothing)$. For an input gate
$x_v$ with $v\in S$, we include $(\{v\},\varnothing)$. At an addition
gate, we include every pair that appears in either input list. At a
multiplication gate, we take a pair $(S',J)$ from one input list and a
pair $(S'',J')$ from the other. For every such choice with
$S'\cap S''=\varnothing$ and $J\cap J'=\varnothing$, we include
$(S'\cup S'',J\cup J')$. At every gate~$h$, we also include
$(\varnothing,\{j\})$ for each $j\in\mathrm{ch}(i)$ with $g_j=h$.
The tuple satisfies~(\ref{it:cc-local}) exactly when the list at $g$
contains $(S,\mathrm{ch}(i))$. Since $|\mathrm{ch}(i)|\le2$, each list
contains at most $2^{\Delta+2}$ pairs, so each instance is built in time
$2^{O((k/r)\log r)}\|C\|^{O(1)}$.

Since \textsc{$k$-Clique} is $\Wone$-complete~\citep{downeyfellows} and
$\FPT=\Wone$, \textsc{Multicolored Clique} with $k'$ parts and $n'$
vertices can be solved in time $f(k')(n')^{O(1)}$ for a computable
function~$f$, which we may assume to be nondecreasing and explicitly given.
Each instance has fewer than $6r$ parts, so solving it takes time
$f(6r)(n')^{O(1)}$. Altogether, the running time is
\begin{equation}\label{eq:circuit-time}
  f(6r)\cdot2^{O((k/r)\log r+r\log k)}\cdot\|C\|^{O(1)}.
\end{equation}

\step{Choosing $r$}
Take the
largest integer $r$ with $r\le \log k$ and $f(6r)\le k$.
Then $r$ tends to
infinity at a computable rate. Since $f(6r)\le k$, the
bound~\eqref{eq:circuit-time} is $2^{O((k/r)\log r+r\log k)}\|C\|^{O(1)}$,
which is $2^{o(k)}\|C\|^{O(1)}$ because $\log r/r$ tends to $0$ at a computable
rate and $r\log k\le\log^2k$.
\end{proof}

\Needspace{7\baselineskip}
\subsection{Applications}\label{sec:applications}

All four applications use known constructions. We include the proofs for
completeness.

\begin{proposition}\label[proposition]{prop:scalg}
If $\FPT=\Wone$, then \textsc{Set Cover} is solvable in time $2^{o(n)}(n+m)^{O(1)}$.
\end{proposition}

\begin{proof}
We express the standard subset dynamic program for
\textsc{Set Cover}~\citep{fominkratsch} in polynomial form.
We seek the monomial $\prod_{v\in U}x_v$, the only multilinear monomial of
degree~$n$. Use the polynomial
\[
  \left(1+\sum_{i=1}^m\prod_{v\in S_i}(1+x_v)\right)^t.
\]
The factors choose subsets of at most $t$ input sets. A cover gives the
target monomial by assigning each element to one set containing it, and
every term for the target uses sets covering~$U$. The circuit has
size polynomial in $n$ and~$m$, so \cref{thm:mld} with degree $n$ gives time
$2^{o(n)}(n+m)^{O(1)}$.
\end{proof}

\begin{proposition}\label[proposition]{prop:stalg}
If $\FPT=\Wone$, then \textsc{Unweighted Steiner Tree} is solvable in time
$2^{o(k)}(n+m)^{O(1)}$.
\end{proposition}

\begin{proof}
We use Nederlof's branching-walk formulation~\citep{nederlof}.
Let $Z_v=1+x_v$ for
$v\in T$ and $Z_v=1$ otherwise. For each vertex $v$ and $j\le t$, define
\[
  P_{v,0}=Z_v,\qquad
  P_{v,j}=Z_v\left(\sum_{w\in N_G(v)}P_{w,j-1}
         +\sum_{a=1}^{j-1}P_{v,a}P_{v,j-a}\right)\quad(j\ge1).
\]
Each monomial of $P_{v,j}$ corresponds to a connected multigraph containing
$v$ with exactly $j$ edges of~$G$, counted with multiplicity, and is a
product of variables labeling terminals of that multigraph. Indeed, the
first sum adds one copy of $vw$, and the second joins two connected
multigraphs at~$v$. Every tree rooted at $v$ can be built by these
operations, and the factors $Z_u$ allow any subset of its terminals to be
marked exactly once.

In the polynomial-size circuit with output $\sum_{j=0}^tP_{s,j}$, the
monomial $\prod_{v\in T}x_v$ therefore occurs exactly when there is a
Steiner tree within budget, and \cref{thm:mld} with degree $k$ gives time
$2^{o(k)}(n+m)^{O(1)}$.
\end{proof}

\begin{proposition}\label[proposition]{prop:cvcalg}
If $\FPT=\Wone$, then \textsc{Connected Vertex Cover} is solvable in time
$2^{o(k)}(n+m)^{O(1)}$.
\end{proposition}

\begin{proof}
Handle graphs with at most one edge directly. Fix a threshold $s\ge2$
and start with $F=\varnothing$. While some vertex $v$ is incident to at
least $s$ uncovered edges, branch by adding to $F$ either $v$ or all its
neighbors along those edges. Stop at $|F|=k$ and discard branches with
$|F|>k$. Each surviving path has length at most $k$ and takes the
neighbors branch at most $\lfloor k/s\rfloor$ times. Thus the number of
surviving leaves is at most
$\sum_{i=0}^{\lfloor k/s\rfloor}\binom{k}{i}\le 2^{O((k/s)\log s)}$.

At each leaf, we adapt the edge-subdivision reduction to
\textsc{Steiner Tree}~\citep{cutcount}. Let $q$ be the number of uncovered
edges. Discard the branch if $q>s(k-|F|)$.
Otherwise, add a terminal adjacent to both endpoints of each uncovered
edge, make every vertex of $F$ a terminal, and set the edge budget to
$k+q-1$. There are $|F|+q\le sk$ terminals.

Given a connected vertex cover of size at most $k$ containing~$F$, take
a spanning tree of the cover. Attaching each new terminal to an endpoint
in the cover gives a Steiner tree within budget. Conversely, a Steiner
tree within budget uses at most $k$ original vertices, including $F$ and
an endpoint of each uncovered edge. These vertices remain connected in~$G$,
since any path through a new terminal can use the original edge instead.

There are $2^{O((k/s)\log s)}$ branches, each with at most $sk$ terminals,
so \cref{prop:stalg} gives a total running time of
$2^{O((k/s)\log s)+o(sk)}(n+m)^{O(1)}$. Let $sk/\delta(sk)$ bound the
$o(sk)$ term, where $\delta$ is nondecreasing and tends to infinity.
Taking $s=\Theta(\sqrt{\delta(k)})$ gives $(k/s)\log s=o(k)$ and
$sk/\delta(sk)\le sk/\delta(k)=O(k/\sqrt{\delta(k)})=o(k)$.
\end{proof}

\begin{proposition}\label[proposition]{prop:dpalg}
If $\FPT=\Wone$, then \textsc{Directed $k$-Path} is solvable in time
$2^{o(k)}(n+m)^{O(1)}$.
\end{proposition}

\begin{proof}
Koutis~\citep{koutis} introduced the use of multilinear monomial
detection for \textsc{$k$-Path}. We use the walk polynomial of
Williams~\citep{williams}.
Assume $k\le n$, and define
\[
  P_{1,v}=x_v,\qquad
  P_{i,v}=x_v\sum_{(w,v)\in E(G)}P_{i-1,w}\quad(2\le i\le k).
\]
The output $\sum_vP_{k,v}$ generates the monomials of walks on $k$
vertices, and a multilinear monomial corresponds to a simple path. So
\cref{thm:mld} gives time $2^{o(k)}(n+m)^{O(1)}$.
\end{proof}

\section{Fast algorithms imply \texorpdfstring{$\FPT=\Wone$}{FPT = W[1]}}\label{sec:hard}

We show that each of statements~(\ref{it:sc})--(\ref{it:dp}) of
\cref{thm:main} implies $\FPT=\Wone$. Together with \cref{sec:alg}, this
proves \cref{thm:main}. We first show that if $\Pi$ admits a subexponential-time algorithm, then
a reduction from \textsc{$k$-Clique} to $\Pi$ with a logarithmic parameter
gives an FPT algorithm for \textsc{$k$-Clique}.

\begin{lemma}\label[lemma]{lem:rate}
Suppose \textsc{$k$-Clique} on $n$ vertices reduces in time $g(k)n^{O(1)}$ to a
problem $\Pi$ with parameter $p\le h(k)\log n$, where $g,h$ are computable. If $\Pi$ is solvable in time
$2^{o(p)}N^{O(1)}$ on inputs of size $N$, then $\FPT=\Wone$.
\end{lemma}

\begin{proof}
By assumption, $\Pi$ is solvable in time $2^{p/\delta(p)}N^{O(1)}$,
where $\delta$ is computable,
positive, and nondecreasing with $\delta(p)\to\infty$. Let $p_0(k)$ be
the smallest integer with $\delta(p_0(k))\ge h(k)$, which is computable
from~$k$. We claim that $2^{p/\delta(p)}\le2^{p_0(k)/\delta(0)}n$. Indeed, since
$\delta$ is nondecreasing, we have the following.
\begin{itemize}[itemsep=1pt]
\item If $p\ge p_0(k)$, then $\delta(p)\ge\delta(p_0(k))\ge h(k)$, so
  $p/\delta(p)\le p/h(k)\le\log n$.
\item If $p<p_0(k)$, then $p/\delta(p)\le p_0(k)/\delta(0)$.
\end{itemize}
The output of the reduction has size at most its running time
$g(k)n^{O(1)}$, so the target algorithm takes time
$2^{p_0(k)/\delta(0)}n\cdot(g(k)n^{O(1)})^{O(1)}$ on it. Together with the
reduction, this solves \textsc{$k$-Clique} in time $f(k)n^{O(1)}$ for a
computable~$f$. Since \textsc{$k$-Clique} is
$\Wone$-complete~\citep{downeyfellows}, this gives $\FPT=\Wone$.
\end{proof}

\subsection{Hardness via \textsc{Set Cover}}

\begin{proposition}\label[proposition]{prop:schard}
If any of \textsc{Set Cover}, \textsc{Unweighted Steiner Tree}, and
\textsc{Connected Vertex Cover} is solvable in time $2^{o(p)}(n+m)^{O(1)}$
for its parameter~$p$, then $\FPT=\Wone$.
\end{proposition}

\begin{proof}
Kundu et al.~\citep{reverse} reduce \textsc{$k$-Clique}
on $n$ vertices to \textsc{Set Cover} with $u=O(k^2\log n)$ universe elements
and budget $t=k+\binom{k}{2}$. Cygan et al.~\citep{cygan} reduce \textsc{Set Cover} to
\textsc{Unweighted Steiner Tree} with $u+1$ terminals and to
\textsc{Connected Vertex Cover} with budget $u+t+1$. All reductions take polynomial time and each output parameter is
$O(k^2\log n)$, so \cref{lem:rate} applies.
\end{proof}

\subsection{Directed \texorpdfstring{$k$}{k}-path}

\begin{proposition}\label[proposition]{prop:dphard}
If \textsc{Directed $k$-Path} is solvable in time $2^{o(k)}(n+m)^{O(1)}$, then
$\FPT=\Wone$.
\end{proposition}

\begin{proof}
Let $(G,k)$ be an instance of \textsc{$k$-Clique}, where $G$ has $n$
vertices. We construct in polynomial time a directed graph $H$ and
an integer $K\le20k^2\log n$ such that $G$ has a $k$-clique if and only if
$H$ has a directed path on $K$ vertices. Then \cref{lem:rate} with
$h(k)=20k^2$ gives $\FPT=\Wone$.

\step{Encoding cliques}
We call the pairs $(i,j)$ with $1\le i\le j\le k$ \emph{cells}. There are
$S=k(k+1)/2$ cells, and a cell $(i,j)$ is \emph{even} or \emph{odd}
according to the parity of $i+j$. An ordered pair $(x,y)$ of vertices
of $G$ is \emph{allowed} for $(i,j)$ if $x=y$ in case $i=j$ and
$xy\in E(G)$ in case $i<j$. Suppose that every cell $(i,j)$ is assigned an
allowed pair $(x_{ij},y_{ij})$ such that $x_{ij}=x_{i,j+1}$ for $j<k$ and
$y_{ij}=y_{i+1,j}$ for $i<j$. Then the vertices
$v_i=x_{ii}=y_{ii}$ satisfy $x_{ij}=v_i$ and $y_{ij}=v_j$ for all $i\le j$,
so $\{v_1,\dots,v_k\}$ is a $k$-clique. Conversely, a $k$-clique
$\{v_1,\dots,v_k\}$ gives such an assignment $(x_{ij},y_{ij})=(v_i,v_j)$.

\step{Overall strategy}
Order the cells lexicographically as $\sigma_1,\dots,\sigma_S$.
For each cell $\sigma_p$, we build a gadget in which choosing an allowed
pair $(x,y)$ corresponds to choosing a path between its endpoints. We then identify vertices of the
gadgets for horizontally or vertically adjacent cells so that the chosen
paths have pairwise disjoint sets of internal vertices exactly when the
first entries are equal along each row and the second entries are equal
along each column.

\step{Cell gadgets}
Fix the cell $\sigma$. Encode the vertices of $G$ as distinct binary words
of length $\ell=\lceil\log n\rceil$. For a word $w$ of length $\ell$ and $t\in[\ell]$, let $w_{\le t}$
be its prefix of length $t$. For a nonempty word $w$, let $\bar w$
denote the word obtained from $w$ by flipping its last bit.
Order the $4\ell$ triples $(\tau,t,a)$ with
$\tau\in\{\mathrm{row},\mathrm{col}\}$, $t\in[\ell]$, and $a\in\{0,1\}$
as $\lambda_1,\dots,\lambda_{4\ell}$ such that row triples come before
column triples, row triples are sorted by increasing $t$, column triples
by decreasing $t$, and ties are broken by $a$.

The \emph{cell gadget} of $\sigma$ has two vertices $s,s'$ and, for each
triple $(\tau,t,a)$, a set $L_\sigma(\tau,t,a)$ containing two vertices
$w^+,w^-$ for each binary word $w$ of length $t$.
For each layer $\lambda_r=(\tau,t,a)$ and each $w\in\{0,1\}^t$, let
$(\alpha_r(w),\beta_r(w))$ be $(\bar w^+,\bar w^-)$ if $\sigma$ is even
and $(w^-,w^+)$ if $\sigma$ is odd.
For each layer $\lambda_r=(\tau,t,a)$, add all arcs
$\alpha_r(w)\to\beta_r(w)$ with $w\in\{0,1\}^t$.
Consider $\{s\}$ as layer $0$ and $\{s'\}$ as layer $4\ell+1$, with
$\beta_0(\varepsilon)=s$ and $\alpha_{4\ell+1}(\varepsilon)=s'$,
where $\varepsilon$ is the empty word. Add the inter-layer arcs as follows.
\begin{itemize}[itemsep=1pt]
\item In layers $0,\dots,2\ell$, add
  $\beta_{2t}(w)\to\alpha_{2t+1}(wb)$ for $0\le t<\ell$,
  $w\in\{0,1\}^t$, and $b\in\{0,1\}$, and
  $\beta_{2t-1}(w)\to\alpha_{2t}(w)$ for $1\le t\le\ell$ and
  $w\in\{0,1\}^t$.
\item Between layers $2\ell$ and $2\ell+1$, add
  $\beta_{2\ell}(x)\to\alpha_{2\ell+1}(y)$ for each pair $(x,y)$
  allowed for $\sigma$.
\item In layers $2\ell+1,\dots,4\ell+1$, add
  $\beta_{4\ell-2t}(wb)\to\alpha_{4\ell-2t+1}(w)$ for $0\le t<\ell$,
  $w\in\{0,1\}^t$, and $b\in\{0,1\}$, and
  $\beta_{4\ell-2t+1}(w)\to\alpha_{4\ell-2t+2}(w)$
  for $1\le t\le\ell$ and $w\in\{0,1\}^t$.
\end{itemize}
Each allowed pair $(x,y)$ corresponds to the unique $s$--$s'$ path
containing the arc $\beta_{2\ell}(x)\to\alpha_{2\ell+1}(y)$, namely
\[
\begin{aligned}
  s &\to \alpha_1(x_{\le 1})\to\beta_1(x_{\le 1})\to\cdots
     \to\alpha_{2\ell}(x)\to\beta_{2\ell}(x)\\
    &\to \alpha_{2\ell+1}(y)\to\beta_{2\ell+1}(y)\to\cdots
     \to\alpha_{4\ell}(y_{\le 1})\to\beta_{4\ell}(y_{\le 1})\to s'.
\end{aligned}
\]

\renewcommand{\topfraction}{0.95}
\renewcommand{\textfraction}{0.05}
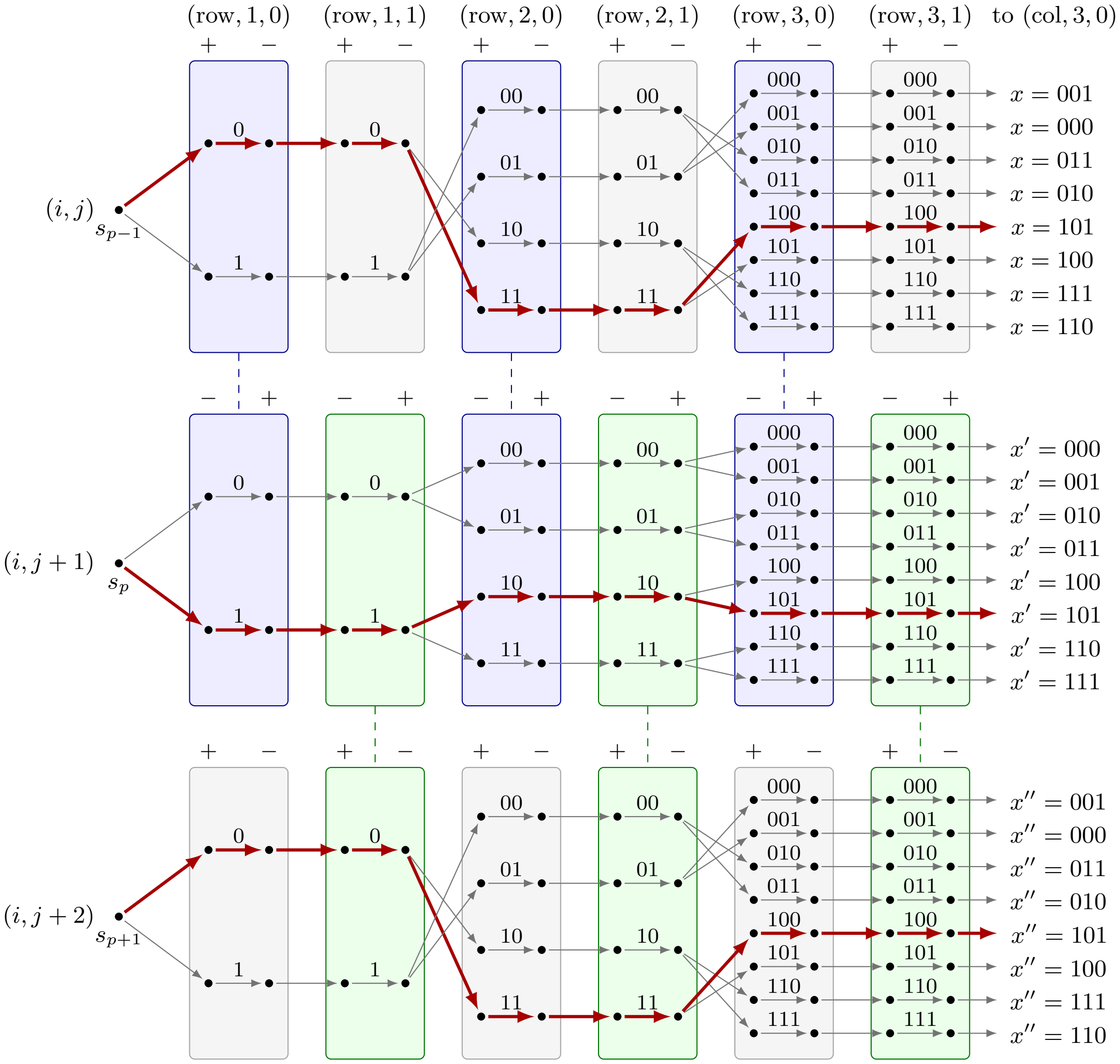
\begin{figure}[t]
\centering
\begin{tikzpicture}[
  x=1.8cm, y=0.44cm,
  font=\footnotesize,
  vertex/.style={circle, fill, minimum size=3pt, inner sep=0pt},
  gadgetarc/.style={-latex, shorten <=1pt, shorten >=1pt, black!55},
  chosen/.style={gadgetarc, very thick, red!65!black},
  plainbox/.style={draw=black!35, fill=black!4, rounded corners=2pt,
    minimum width=1.3cm, minimum height=3.85cm},
  sharedzero/.style={plainbox, draw=blue!55!black, fill=blue!7},
  sharedone/.style={plainbox, draw=green!45!black, fill=green!8}]
  \def\dropfirst#1#2\relax{#2}
  \def\setword#1#2{%
    \pgfmathtruncatemacro\padded{#2+2^(#1)}%
    \pgfmathparse{bin(\padded)}%
    \edef\word{\expandafter\dropfirst\pgfmathresult\relax}}
  \def\chosenX{5}
  \def\setblock#1{%
    \pgfmathtruncatemacro\prefix{floor(\chosenX/2^(3-#1))}%
    \pgfmathtruncatemacro\chosenBlock{\prefix+\flip-2*\flip*mod(\prefix,2)}}
  \foreach \column/\pairColor/\prefixlength in
    {1/0/1,2/1/1,3/0/2,4/1/2,5/0/3,6/1/3}
    \node at (\column,2.3) {$(\mathrm{row},\prefixlength,\pairColor)$};
  \node[anchor=west] at (6.45,2.3) {to $(\mathrm{col},3,0)$};
  \foreach \g/\flip/\bandY/\cellName/\startName/\entryName/\inSign/\outSign/%
      \zeroStyle/\oneStyle in
    {a/1/0/{(i,j)}/{s_{p-1}}/x/+/-/sharedzero/plainbox,
     b/0/-10.6/{(i,j+1)}/{s_p}/{x'}/-/+/sharedzero/sharedone,
     c/1/-21.2/{(i,j+2)}/{s_{p+1}}/{x''}/+/-/plainbox/sharedone} {
    \foreach \column/\pairColor/\prefixlength in
      {1/0/1,2/1/1,3/0/2,4/1/2,5/0/3,6/1/3} {
      \ifnum\pairColor=0 \let\boxStyle\zeroStyle\else\let\boxStyle\oneStyle\fi
      \node[\boxStyle] (\g-box-\column) at (\column,\bandY-3.4) {};
      \node[font=\scriptsize] at ([xshift=-4mm]\column,\bandY+1.45) {$\inSign$};
      \node[font=\scriptsize] at ([xshift=4mm]\column,\bandY+1.45) {$\outSign$};
      \setblock{\prefixlength}
      \pgfmathtruncatemacro\lastBlock{2^\prefixlength-1}
      \foreach \block in {0,...,\lastBlock} {
        \pgfmathsetmacro\blockY{\bandY-(\block+0.5)*2^(3-\prefixlength)+0.5}
        \ifnum\block=\chosenBlock \def\arcStyle{chosen}\else\def\arcStyle{gadgetarc}\fi
        \node[vertex] (\g-\column-\block-in) at ([xshift=-4mm]\column,\blockY) {};
        \node[vertex] (\g-\column-\block-out) at ([xshift=4mm]\column,\blockY) {};
        \setword{\prefixlength}{\block}
        \node[above=0.7mm, inner sep=0.5pt, font=\scriptsize]
          at (\column,\blockY) {$\word$};
        \draw[\arcStyle] (\g-\column-\block-in) -- (\g-\column-\block-out);
      }
    }
    \node[vertex, label=below:$\startName$] (\g-start) at (0.12,\bandY-3.5) {};
    \node[anchor=east] at (0.02,\bandY-3.5) {$\cellName$};
    \setblock{1}
    \foreach \block in {0,1} {
      \ifnum\block=\chosenBlock \def\arcStyle{chosen}\else\def\arcStyle{gadgetarc}\fi
      \draw[\arcStyle] (\g-start) -- (\g-1-\block-in);
    }
    \foreach \column/\prefixlength in {1/1,3/2,5/3} {
      \pgfmathtruncatemacro\nextColumn{\column+1}
      \pgfmathtruncatemacro\lastBlock{2^\prefixlength-1}
      \setblock{\prefixlength}
      \foreach \block in {0,...,\lastBlock} {
        \ifnum\block=\chosenBlock \def\arcStyle{chosen}\else\def\arcStyle{gadgetarc}\fi
        \draw[\arcStyle] (\g-\column-\block-out) -- (\g-\nextColumn-\block-in);
      }
    }
    \foreach \column/\prefixlength in {2/1,4/2} {
      \pgfmathtruncatemacro\nextColumn{\column+1}
      \pgfmathtruncatemacro\lastBlock{2^\prefixlength-1}
      \pgfmathtruncatemacro\nextLength{\prefixlength+1}
      \setblock{\nextLength}
      \foreach \block in {0,...,\lastBlock} {
        \foreach \bit in {0,1} {
          \pgfmathtruncatemacro\child
            {2*(\block+\flip-2*\flip*mod(\block,2))+\bit}
          \ifnum\child=\chosenBlock \def\arcStyle{chosen}\else\def\arcStyle{gadgetarc}\fi
          \draw[\arcStyle] (\g-\column-\block-out) -- (\g-\nextColumn-\child-in);
        }
      }
    }
    \setblock{3}
    \foreach \block in {0,...,7} {
      \ifnum\block=\chosenBlock \def\arcStyle{chosen}\else\def\arcStyle{gadgetarc}\fi
      \pgfmathtruncatemacro\entry{\block+\flip-2*\flip*mod(\block,2)}
      \setword{3}{\entry}
      \draw[\arcStyle] (\g-6-\block-out) -- ++(0.36,0)
        node[right, black] {$\entryName=\word$};
    }
  }
  \foreach \column in {1,3,5}
    \draw[dashed, blue!55!black] (a-box-\column.south) -- (b-box-\column.north);
  \foreach \column in {2,4,6}
    \draw[dashed, green!45!black] (b-box-\column.south) -- (c-box-\column.north);
\end{tikzpicture}
\caption{The row parts of the cell gadgets of $\sigma_p=(i,j)$,
$\sigma_{p+1}=(i,j+1)$, and $\sigma_{p+2}=(i,j+2)$ for $\ell=3$, with $i$
and $j$ even. Each box is a set $L_\sigma(\mathrm{row},t,a)$, labeled by
its triple. For each word $w$, the dots on the left and right represent $w^+$ and
$w^-$, respectively, in boxes marked $+\, -$, and vice versa in boxes
marked $-\, +$. Boxes joined by a dashed line are
identified. Blue boxes ($a=0$) are shared by $(i,j)$ and $(i,j+1)$, and
green boxes ($a=1$) by $(i,j+1)$ and $(i,j+2)$.
Thick arcs show $x=x'=x''=101$; in every pair of identified boxes, the two
thick paths visit different words.}
\label{fig:gadget-rows}
\end{figure}

\step{Identifying vertices}
For each $p\in[S-1]$, identify $s'$ of the gadget for $\sigma_p$ with
$s$ of the gadget for $\sigma_{p+1}$ and denote the resulting vertex
by $s_p$. Denote $s$ of the first gadget by $s_0$ and $s'$ of the last
gadget by $s_S$.

For all cells $(i,j)$ and $(i,j+1)$ and every $t\in[\ell]$, we identify
$L_{(i,j)}(\mathrm{row},t,a)$ with $L_{(i,j+1)}(\mathrm{row},t,a)$, where
$a$ is the parity of $j$. Similarly, for all cells $(i,j)$ and $(i+1,j)$
and every $t\in[\ell]$, we identify $L_{(i,j)}(\mathrm{col},t,a)$ with
$L_{(i+1,j)}(\mathrm{col},t,a)$, where $a$ is the parity of $i$.
Identifying two such sets means identifying $w^+$ with $w^+$ and $w^-$
with $w^-$ for every word $w$ of length $t$. Let $H$ denote the resulting graph. For each $r\in[4\ell]$, let $V_r$
be the union of the sets $L_\sigma(\lambda_r)$ over all cells $\sigma$.
These layers are disjoint since vertices are identified only within
the same layer.
See \cref{fig:gadget-rows} for the row half of the construction.

For each pair $(x,y)$ allowed for $\sigma_p$, let $Q_p(x,y)$ denote
the corresponding path from $s_{p-1}$ to $s_p$ in its gadget.

\begin{claim}\label[claim]{cl:disjoint-cell-paths}
For each $p\in[S]$, choose a pair $(x_p,y_p)$ allowed for $\sigma_p$.
The paths $Q_p(x_p,y_p)$, $p\in[S]$, have pairwise disjoint sets of
internal vertices if and only if the first
entries are equal along each row and the second entries are equal
along each column.
\end{claim}

\begin{claimproof}
By the parity rule for $a$, each set $L_\sigma(\tau,t,a)$ is identified
with at most one other set, in an adjacent cell of the opposite parity.
Consider horizontally adjacent cells with first entries $x$ in the even
cell and $x'$ in the odd cell. For each $t\in[\ell]$, the two paths visit the vertices labeled by
$\overline{x_{\le t}}$ and $x'_{\le t}$, respectively, in the row layer
shared by these cells for prefix length $t$. These words coincide exactly when $t$ is
the first position at which $x$ and $x'$ differ. Thus the paths share
an internal vertex if and only if $x\ne x'$. The same argument applies
to the second entries of vertically adjacent cells.
\end{claimproof}

\step{From a clique to a path}
Let $K=S(8\ell+1)+1$. Given a $k$-clique, take the assignment
$(x_{ij},y_{ij})=(v_i,v_j)$ from above, and concatenate the paths
$Q_p(x_{ij},y_{ij})$ for $p=1,\dots,S$, where $\sigma_p=(i,j)$. This gives an $s_0$--$s_S$ walk of length $K-1$. By \cref{cl:disjoint-cell-paths}, the
concatenated paths have pairwise disjoint sets of internal vertices,
so the walk is a path on $K$ vertices.

\step{From a path to a clique}
Let $W$ be a simple path in $H$ on $K$ vertices. A \emph{segment} of $W$
is a maximal subpath that avoids $s_0,\dots,s_S$.

\begin{claim}\label[claim]{cl:segment-layers}
The path $W$ contains all of $s_0,\dots,s_S$, and every segment of $W$ contains exactly two vertices of each layer $V_r$, $r\in[4\ell]$.
\end{claim}

\begin{claimproof}
Every arc either joins $w^+$ and $w^-$ for the same word $w$ in a set $L_\sigma(\lambda_r)$,
goes from $V_r$ to $V_{r+1}$ for some $r<4\ell$, goes from $s_{p-1}$
to $V_1$ for some $p\in[S]$, or goes from $V_{4\ell}$ to $s_p$ for
some $p\in[S]$. Hence a segment has at most two
vertices in each $V_r$ and at most $8\ell$ vertices in total. Since $s_0$ has indegree zero and $s_S$ has outdegree zero, only $s_1,\dots,s_{S-1}$ can separate consecutive segments. Hence $W$ has at most $S$ segments. Since each has at most $8\ell$ vertices and $K=(S+1)+8S\ell$, $W$ must contain all $S+1$ vertices $s_0,\dots,s_S$ and have $S$ segments of $8\ell$ vertices each. Thus every segment contains exactly two vertices of each $V_r$.
\end{claimproof}

Take a segment of $W$ that starts after $s_{p-1}$. We prove that $W$
reaches $s_p$ without leaving the gadget for the cell $\sigma_p$.
Suppose $W$ first leaves the gadget for $\sigma_p$ in layer $V_r$.
It can only switch to the gadget for an adjacent cell, which traverses
the same $w^+,w^-$ in the opposite order. Thus $W$ must leave $V_r$ at
the vertex where it entered. It would then use only one
vertex of $V_r$, contrary to \cref{cl:segment-layers}.

For some pair $(x,y)$ allowed for $\sigma_p$, the subpath from $s_{p-1}$
to $s_p$ uses the arc $\beta_{2\ell}(x)\to\alpha_{2\ell+1}(y)$ and
therefore coincides with $Q_p(x,y)$ by uniqueness.
By \cref{cl:disjoint-cell-paths}, the first entries are equal along each row and the second
entries are equal along each column, so the diagonal cells give a
$k$-clique in $G$.

\step{Size}
Each set $L_\sigma(\lambda)$ has fewer than $4n$ vertices, and there are
$4S\ell$ such sets, so $H$ has $O(S\ell n)$ vertices and can be
constructed in polynomial time. Since $S\le k^2$ and $\ell\le 2\log n$,
we have $K=S(8\ell+1)+1\le 20k^2\log n$.
\end{proof}

\section{Concluding remarks}\label{sec:remarks}

The \emph{miniaturization} of a problem with parameter $p$ pads the input
by a unary number $M$ and uses parameter $\lceil p/\log M\rceil$.
By the miniaturization theorem~\citep{chenflummini,chengrohe}, a problem is
solvable in time $2^{o(p)}$ times a polynomial in its input size if and only
if its miniaturization is fixed-parameter tractable. By \cref{thm:main}, the
miniaturization of each of the four problems is therefore fixed-parameter
tractable if and only if $\FPT=\Wone$.

We expect the list of problems that admit subexponential-time
algorithms exactly when $\FPT=\Wone$ to grow. Further examples we found
include \textsc{Coloring} parameterized by the vertex deletion distance to a
disjoint union of at most two cliques, and \textsc{Binary Matroid Girth}
parameterized by rank.
Which other problems belong to this list?

For each of the four problems, the fastest known (randomized) algorithms run in time
$2^{p}$ times a polynomial, where $p$ is the parameter. Is this a
coincidence? For instance, does a $(2-\epsilon)^p$-time algorithm for one of
them, for some $\epsilon>0$, give such algorithms for the others?

\section*{AI usage}
We used ChatGPT to explore which problems admit subexponential-time
algorithms exactly when $\FPT=\Wone$.
After examining the individual proofs carefully, we
formulated \cref{thm:mld} to unify the subexponential algorithms in this
paper under $\FPT=\Wone$.

\bibliographystyle{plainnat}
\bibliography{references}

\appendix
\section{Deterministic proof of the hashing lemma}\label[appendix]{sec:hash}

\begin{hashrestatement}
\hashstatement
\end{hashrestatement}

We prove \cref{lem:hash} by the construction of Belova et
al.~\citep[Theorem~5.5]{belova}, with smaller blocks. Their construction
already gives such a family, but it takes time
$2^{9k}n^{O(1)}$, because it searches exhaustively for maps on blocks of
$k/\log k$ elements. We use blocks of polylogarithmic size instead.

In this appendix, we write $[m]=\{0,\dots,m-1\}$ and identify $V$ with~$[n]$.
An \emph{$(N,s,m)$-splitter} is a family of maps $[N]\to[m]$ such that for
every set $S\subseteq[N]$ of $s$ elements, some member takes each value on
at least $\lfloor s/m\rfloor$ and at most $\lceil s/m\rceil$ elements of~$S$.
For $m\ge s$, this means that some member is injective on~$S$, and hence on
every subset of~$S$. Let $\ell=\lceil\log^2k\rceil$ and
$h=\lceil k/\ell\rceil$. We use the following splitters.
\begin{itemize}[itemsep=1pt]
\item An $(n,k,k^2)$-splitter $\mathcal A$ of size $O(k^6\log k\log n)$
  whose members can be computed in time $(nk)^{O(1)}$
  each~\citep[Theorem~3(iv)]{nss}.
\item A $(k^2,k,h)$-splitter $\mathcal B$ of size at most $k^{2h}$ that can
  be computed in time $k^{O(h)}$~\citep[Lemma~3]{nss}.
\item A $(k^2,\ell,r\ell)$-splitter $\mathcal C$ of size
  $O(e^{\ell/r}\ell\log k)$ that can be computed in time
  $O((\ell k^2)^{3\ell})$; see the proof of~\citep[Lemma~5.4]{belova}.
\end{itemize}

\begin{proof}[Proof of \cref{lem:hash}]
Each $a\in\mathcal A$ maps $V$ to $[k^2]$, each $b\in\mathcal B$ maps $[k^2]$
to $[h]$, and each $c\in\mathcal C$ maps $[k^2]$ to $[r\ell]$.
Following~\citep[Theorem~5.5]{belova}, we combine them in three steps: shrink
$V$ to $[k^2]$ by some $a$, split $[k^2]$ into $h$ parts $b^{-1}(i)$ by some
$b$, and map the $i$th part to its own copy of $[r\ell]$ by some $c_i$, for
each $i\in[h]$. That is, for every choice of
$a\in\mathcal A$, $b\in\mathcal B$, and $c_0,\dots,c_{h-1}\in\mathcal C$, the
family contains the map
\[
  f\colon V\to[h]\times[r\ell],\qquad f(x)=\bigl(i,c_i(y)\bigr)
  \quad\text{where }y=a(x)\text{ and }i=b(y).
\]
Since $h\ell<k+\ell\le2k$, the set $[h]\times[r\ell]$ has at most $2rk$
elements, so we can view $f$ as a map to $[2rk]$.

Let $S$ be a set of $k$ elements of~$V$. We show that some map $f$ in the
family is injective on~$S$. There is an $a\in\mathcal A$ that is
injective on~$S$. There is a $b\in\mathcal B$ that takes each value on at most
$\lceil k/h\rceil\le\ell$ elements of $a(S)$. For each $i\in[h]$, there is a
$c_i\in\mathcal C$ that is injective on $a(S)\cap b^{-1}(i)$, since this set
has at most $\ell$ elements. Let $f$ be the map given by these $a$, $b$, and
$c_0,\dots,c_{h-1}$. Now let $x\ne x'$ be elements of~$S$, so that
$a(x)\ne a(x')$. If $a(x)$ and $a(x')$ lie in different parts, then $f(x)$ and
$f(x')$ differ in the first coordinate. If both lie in the $i$th part, then
they differ in the second coordinate, because $c_i$ is injective on
$a(S)\cap b^{-1}(i)$. Hence $f$ is injective on~$S$.

The family has size
\[
  |\mathcal A|\cdot|\mathcal B|\cdot|\mathcal C|^h
  \le O(k^6\log k\log n)\cdot k^{2h}\cdot O(e^{\ell/r}\ell\log k)^h
  =e^{h\ell/r}k^{O(h)}\log n.
\]
Here $h\ell\le2k$, and $h\le k/\log^2k+1$, so $k^{O(h)}=2^{O(k/\log k)}$.
As $r\le\log k$, the size is $2^{O(k/r)}\log n$. Computing $\mathcal C$ takes time
$O((\ell k^2)^{3\ell})=2^{O(\log^3k)}$, which is $2^{O(k/r)}$, so the whole
family can be computed in $2^{O(k/r)}n^{O(1)}$ time.
\end{proof}

\end{document}